\documentclass[
reprint,
superscriptaddress,
 amsmath,amssymb,
 aps,
]{revtex4-2}
\usepackage{graphicx}% Include figure files
\graphicspath{{Figures/}}
\usepackage{dcolumn}% Align table columns on decimal point
\usepackage{bm}% bold math
\usepackage[
colorlinks=true,
linkcolor=blue,
citecolor=blue,
urlcolor=blue
]{hyperref}
\usepackage{subcaption}
\usepackage{mwe}
\usepackage{float}
\usepackage[justification=justified,singlelinecheck=false]{caption}
\usepackage{titlesec}
\usepackage{bibunits}

\titleformat{\section}[hang]{\normalfont\bfseries}{\thesubsection}{1em}{}
\titleformat{\subsection}[hang]{\normalfont\bfseries}{\thesubsection}{1em}{}
\titleformat{\subsubsection}[hang]{\normalfont\itshape}{\thesubsubsection}{1em}{}
\titleformat{\section}{\normalfont\bfseries\Large}{\thesection}{1em}{}

\newcommand{\beginsupplement}{%
  \setcounter{table}{0}%
  \setcounter{figure}{0}%
  \setcounter{section}{0}%
  \setcounter{equation}{0}%
  \renewcommand{\thetable}{S\arabic{table}}%
  \renewcommand{\thefigure}{S\arabic{figure}}%
  \renewcommand{\thesection}{S\arabic{section}}%
  \renewcommand{\theequation}{S\arabic{equation}}%
}

\begin{document}

\preprint{APS/123-QED}

\title{Nanoscale Electron Beam Patterning Using Engineered Photoemission Contrast}

\author{Anagha Ullattuparambil}
\affiliation{Department of Physics, Arizona State University, Tempe, Arizona 85287, USA}

\author{Michael Kaemingk}
\affiliation{Cornell Laboratory for Accelerator-Based Sciences and Education, Cornell University, Ithaca, New York 14853, USA}
\affiliation{Los Alamos National Laboratory, Los Alamos, New Mexico 87545, USA}

\author{Mansoure Moeini Rizi}
\affiliation{Department of Physics, Arizona State University, Tempe, Arizona 85287, USA}

\author{Adam Bartnik}
\affiliation{Cornell Laboratory for Accelerator-Based Sciences and Education, Cornell University, Ithaca, New York 14853, USA}

\author{Samuel Levenson}
\affiliation{Cornell Laboratory for Accelerator-Based Sciences and Education, Cornell University, Ithaca, New York 14853, USA}

\author{Adam W Bushmaker}
\affiliation{The Aerospace Corporation, El Segundo, California 90245, USA}

\author{Chris Panetta}
\affiliation{The Aerospace Corporation, El Segundo, California 90245, USA}

\author{Dicky Daniel}
\affiliation{The Aerospace Corporation, El Segundo, California 90245, USA}

\author{Peter Owusu}
\affiliation{Materials Science and Engineering, Arizona State University, Tempe, Arizona 85287, USA}

\author{Atharva Kulkarni}
\affiliation{Department of Physics and Astronomy, University of California Los Angeles, Los Angeles, California 90095, USA}

\author{David Garcia}
\affiliation{Department of Physics and Astronomy, University of California Los Angeles, Los Angeles, California 90095, USA}

\author{Pietro Musumeci}
\affiliation{Department of Physics and Astronomy, University of California Los Angeles, Los Angeles, California 90095, USA}

\author{Siddharth Karkare}
\email{karkare@asu.edu}
\affiliation{Department of Physics, Arizona State University, Tempe, Arizona 85287, USA}
\author{Jared Maxson}
\email{maxson@cornell.edu}
\affiliation{Cornell Laboratory for Accelerator-Based Sciences and Education, Cornell University, Ithaca, New York 14853, USA}

\begin{abstract}

Photoemission electron sources are used in a wide array of electron-optical systems, ranging from synchrotron radiation sources, to colliders, to ultrafast or spin-polarized electron microscopies. A grand goal of beam physics is to control electron beams at the individual particle level. This generally requires sub-micron spatial addressing of particle locations, which if done in photoemission, is challenged by the optical diffraction limit. Here we demonstrate a flexible technique to overcome this limit by shaping the photoemission efficiency via nanolithography, and demonstrate emitters as small as 150~nm in diameter with edge sharpness below 300~nm, and quantum efficiency contrast as small as $\sim 10^{-7}$. We show that this general principle is applicable to robust metallic photocathodes, high-efficiency semiconductor photocathodes, and spin-polarized emission.

\end{abstract}

\maketitle

Controlling electron beams at the level of individual particles is a grand challenge of beam physics, with impacts spanning particle accelerators for high energy and nuclear physics, x-ray synchrotron radiation generation, and electron microscopy \cite{Nagaitsev2021ABP}. Manipulation of electrons at the source is a promising means to achieve this grand goal: addressing emission locations in space and time is proposed for many advanced schemes to generate intense, coherent radiation \cite{Graves2012PRL, Nanni2018, Wong2024}, sub-shot-noise statistics \cite{Gover2012, Haindl2025, Haindl2023, Meier2023} in radiation and microscopy, and even quantum control for enhanced electron microscopy and free electron quantum optics \cite{Classen2025, Ruimy2025, Koppell2022, Arend2025, ent1, ent2}.

Photoemission with short pulse lasers provides the state of the art in temporal precision and energy coherence \cite{karkare-ultracold}, and provides access to spin-polarized electron beams \cite{Yu2020}. But at modern multi-particle beam densities, spatially addressing individual electrons generally requires going beyond the optical diffraction limit: localization at sub-micron length scales is required, as we quantify below. Using sharp metallic needle tips to confine emission to the nanoscale has been vital for the progress of electron microscopy \cite{houdellier_development_2015, wu_stable_2025, liu_advances_2021}, as it provides greater transverse wave coherence with shrinking source size both in photoemission and field emission mode \cite{heer_carbon_1995, de_jonge_high_2002, Fink1988, back_electron_2019, feist2017ultrafast, Houdellier2018, Hommelhoff2006, Ehberger2015}, and such tips can be arrayed to generate higher flux, or novel interactions with individual particles from one \cite{Meier2023, Haindl2023} or multiple sites \cite{Classen2025, bruckner_gold_2024}. However, sharp tips and their arrays have limited spatial programmability and cannot function reliably in the high field RF guns used in accelerators without modification.

Here we study a very flexible paradigm for spatial control of particle emission: nanoengineered photoemission contrast, achieved by lithographically-defined, nearly-flat emission areas, schematized in Fig.~\ref{fig:cartoon}(a-b). We show this contrast can be effected by engineered work function differences or by suppression of viable emission density of states, and we demonstrate emitters from a few microns down to 150 nm in diameter, with edge sharpness below 300 nm, and quantum efficiency contrast as small as $\sim 10^{-7}$. This work builds on original demonstrations of engineered photoemission contrast in negative electron affinity GaAs \cite{Santos1994Patterned, Schneider1998Patterned}. In this work, we show that we can use electron-lithography,  photo-lithography, and ion-beam milling nanofabrication techniques to produce photoemission contrast from a wide range of photoemitter systems, including robust metal photocathodes (Au on Si, Pt on Cu, Y-O on Si), high quantum efficiency photocathodes (Cs$_3$Sb on Si, Cs-Au on Si), and demonstrate patterned spin-polarized photoemission in GaAs. We focus on transverse engineering; longitudinal (emission time) engineering is a distinct and important problem that might be addressed by laser pulse stacking or other gating mechanisms \cite{bazshape, musshape, Wimmer2014, Ahsan2025Evanescent, Teich1985, Kim2010, cbprl} but is beyond the scope of this work.

The emission sizes of relevance are set by the spatial scales of modern electron optical systems. Phase space control of individual or multiple electrons is most conveniently characterized by the beam's emittance, $\varepsilon_{nq}$, where $q$ is a Cartesian coordinate. The transverse normalized emittance from a source whose momentum and position are not correlated is:
\begin{equation}
\varepsilon_{nx}=\sigma_x\sqrt{\langle K_\perp \rangle/m_0c^2}
\label{Emittance_eqn}
\end{equation}
where $\sigma_x$ is the root-mean-squared (rms) emission size, and $\langle K_\perp \rangle$ is the mean transverse energy of the emitted electrons \cite{musumeci2018advances} and $m_0c^2$ is the rest energy of electrons. For individual-electron applications, the emittance $\varepsilon_{nx}$ is bounded from below by the uncertainty principle, $\varepsilon_{nx}\geq \hbar/2 m_0 c$, and $\langle K_\perp \rangle$ is generally a function of the emitter material, temperature, and drive photon energy, in most cases bounded from below by the thermal energy $\langle K_\perp \rangle \geq kT$. The lowest value of $\langle K_\perp \rangle$ demonstrated to date is 5~meV in cryogenically cooled, pristine-crystal photoemitters \cite{karkare-ultracold}. State of the art emittance measurements from sharp tips in transmission electron microscopes \cite{feist2017ultrafast} yield normalized emittances on the order of $\sim 10$~pm; such a source emittance at $\langle K_\perp \rangle = 5$~meV requires an rms source size of 130~nm, or with $\langle K_\perp \rangle = 50$~meV of an rms size of 40~nm. Fortuitously, multi-electron beams in accelerators have a similar scale of mean electron separation. There, space charge-induced dynamics generally determine achievable beam densities \cite{Filippetto2014, BazarovPRL}, and hence average interparticle separation, which we characterize via the Wigner-Seitz radius $a = (3/4\pi n)^{1/3}$, where $n$ is the electron number density. A survey of some of the highest field photoinjector proposals to date \cite{kaemingk2025, tan2026, Rosenzweig2020, Li2024} yields Wigner-Seitz radii in the range of $\sim 100$--$200$~nm, despite varied beamline operating conditions, thanks to the slow variation of the cube root. Sub-micron emission control is therefore vital for individual particle control across electron optics and electron accelerators, and both scales are well within reach of modern electron beam lithography \cite{Manfrinato2017}.

Figure~\ref{fig:cartoon}(c-d) shows an emitter array using a yttrium oxide (Y-O) thin film emitter material patterned on Si, measured with photoemission electron microscopy (PEEM). The array has an emitter site separation of less than 1 $\mu$m, comparable to the Wigner-Seitz radius of modern space-charge dominated injectors. Individual emitters appear with a FWHM of about 300 nm (Fig.~\ref{fig:cartoon}(d)), comparable to the edge sharpness of our other PEEM images discussed below, which includes the  PEEM imaging resolution. The Y-O pattern produced on Si using ion-beam milling exhibits a work function of 3.2 eV, whereas the Si substrate has a significantly larger work function of 4.4 eV. Photoemission contrast is obtained by using a photon energy of 4 eV that lies between the work functions of Y-O and Si. Details of the fabrication, work function measurement and imaging resolution are provided in the supplementary material.

\begin{figure}
    \centering
    \includegraphics[width=\linewidth]{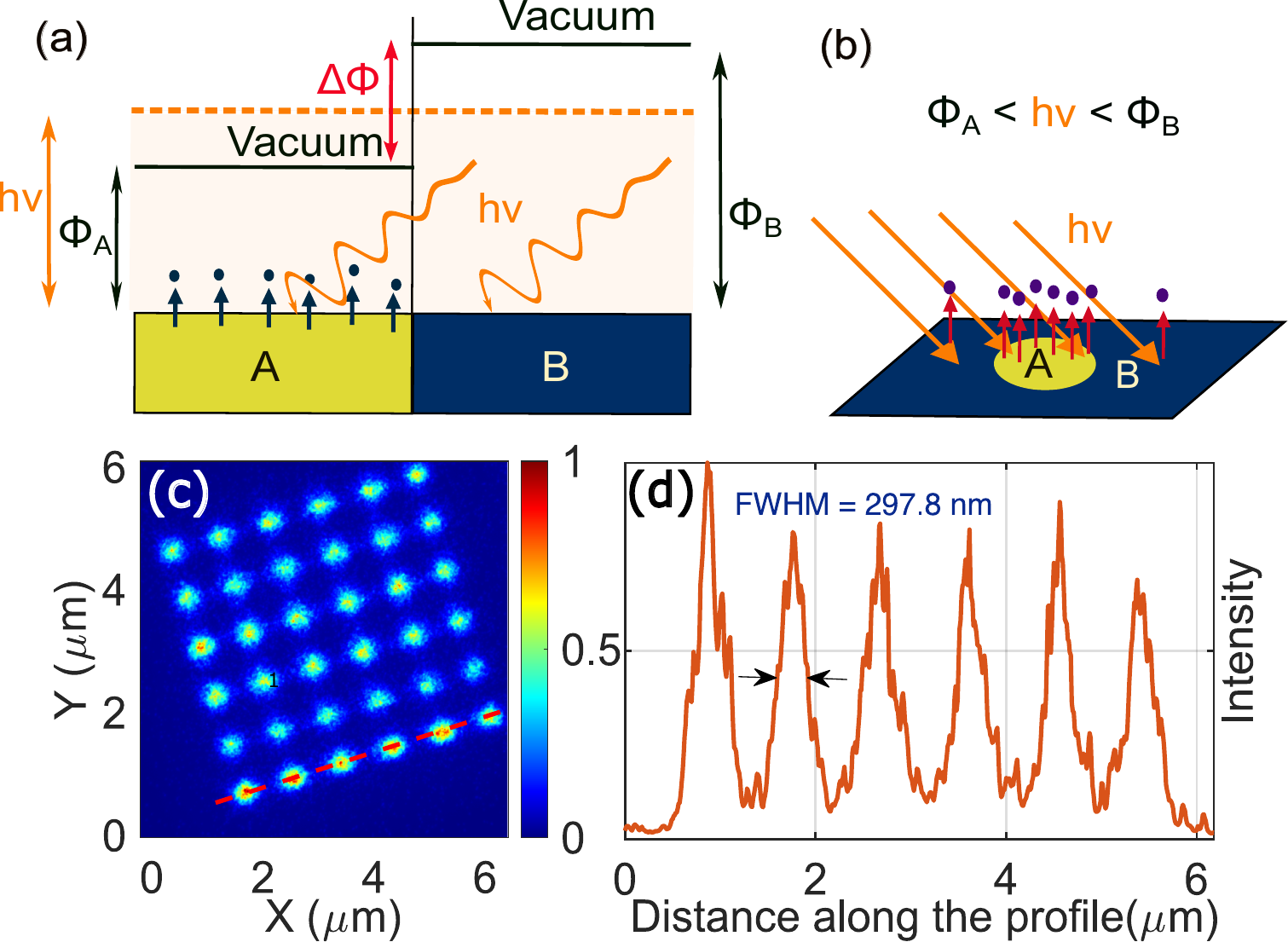}
    \caption{(a, b) Schematic illustration of photoemission from a photoemission-contrast--engineered photocathode when illuminated by photons with energy between the work functions of the two constituent materials. (c) PEEM image of a nanoscale Y-O array on a silicon substrate acquired at a photon energy of 4 eV. (d) Intensity profile taken along the line indicated in (c), with the full width at half maximum (FWHM) marked in the figure.}
    \label{fig:cartoon}
\end{figure}

Photoemission contrast can be quantified using the extinction ratio, defined as the ratio of the substrate quantum efficiency (QE) to that of the intended photoemission material. To theoretically model the photoemission contrast and the extinction ratio, we employ the photoemission model proposed by P. Saha \textit{et al.} \cite{saha2023theory}, which incorporates both the work function and the energy-dependent density of states (DOS) of the material. This model extends the semi-classical three-step model introduced by W. E. Spicer and C. N. Berglund \cite{berglund1964photoemission}, which forms the theoretical foundation for most modern photoemission models used to describe photocathode performance \cite{dowell2009quantum,Feng2015Thermal}. According to this formalism, the probability for an electron to be excited from an initial state of energy $E_i$ to a final state at $E_f = E_i + \hbar\omega$ (upon absorption of a photon with energy $\hbar\omega$) is directly proportional to the product of the number of occupied states at $E_i$ and the number of unoccupied states at $E_f$. 
Under this framework, the QE is expressed as:
\begin{equation}
\resizebox{1\columnwidth}{!}{$
\displaystyle
QE(\hbar \omega) =
\frac{\alpha C_t C_e \int_{-E_{ex} }^{\infty} 
D(E_i) f(E_i) D(E_f) g(E_f) 
E_{k} dE_i}
{\int_{-\infty}^{\infty}D(E_i) f(E_i) D(E_f) g(E_f) dE_i}$}
\label{eqnQE}
\end{equation}
where $\alpha$ accounts for optical absorption by the cathode, $C_t$ is the probability of an electron reaching the surface with sufficient energy for emission, $C_e$ is a constant that includes the two-dimensional density of states for the two transverse directions and has units of $1/\text{energy}$, $f(E)$ is the Fermi--Dirac distribution, which defines the occupation probability of the electrons, 
$f(E) = 1 / [1 + \exp((E - E_{F}) / k T)]$, 
where $E_{F}$ is the Fermi level,  $g(E)= 1-f(E)$, defines the probability that energy state $E$ is empty, $D(E)$ is the density of states at energy $E$, $E_{ex}$ is the excess energy, defined as 
$E_{\text{ex}} = \hbar \omega - E_{\text{vac}}$, 
where $E_{\text{vac}}$ represents the vacuum level position of the cathode material measured relative to the valence band maximum, and $E_k$ is the kinetic energy of the emitted electrons given by 
$E_k = E_i + E_{\text{ex}}$.

The Y-O/Si system produced a relatively poor extinction ratio of greater than $10^{-2}$ that cannot be explained using the above model. We attribute this to defects produced via ion-beam milling process and the unknown composition of the Y-O film. In order to develop a system with a better extinction ratio and develop a better understanding of the photoemission contrast, we developed two systems: 1. Au dots on both p-type and n-type Si using electron beam lithography and 2. Pt dots on Cu using photolithography. The Au dots range from 10~$\mu$m to 150~nm in diameter and the Pt dots are as small as 500~nm (see Supplementary Information for fabrication details). After a two-day ultrahigh-vacuum (UHV) bake-out at 110--130~$^\circ$C, the samples were transferred to a commercial photoemission electron microscope (PEEM)\cite{noauthor_peem_nodate}. Photoemission was characterized using either a $5.27$~eV unpolarized continuous-wave mercury lamp or an s-polarized femtosecond UV laser ($150$~fs, $500$~kHz - Light Conversion Orpheus pumped by Light Conversion Pharos), incident at 65° and focused to a $100~\mu$m FWHM spot on the photocathode. Emission from both the photoemitter and substrate regions was imaged, and the emission spatial distribution, photocurrent, mean transverse energy (MTE), and energy distribution were measured.

Photoelectron energy distribution measurements \cite{kachwala2023demonstration} revealed a pronounced work-function contrast between gold and silicon, and between platinum and copper, with the strongest contrast observed for the gold on p-type silicon system. The measured work functions were $3.6 $~eV for gold and $4.4$~eV for p-type silicon, respectively (see Supplementary Information for details). Clean gold has a much higher work function; we attribute the low value to organic adsorbates introduced during nanofabrication  \cite{Broker2008Gold,Lindell2008Integer,workfunction_gold_1, workfunction_gold_2}. This 0.8~eV offset allows photoemission to be confined to the Au dot. For any photon energy inside this window, the Si substrate sits below threshold while the Au still emits. Pt on Cu shows the same behavior in an all-metal structure, which should be more robust in an RF gun. Figures \ref{Dots_images}(a) and \ref{Dots_images}(b) present PEEM images of a $10~\mu$m gold dot and a $150$~nm gold dot, respectively, while Fig. \ref{Dots_images}(c) shows a $500$~nm platinum dot on copper. Error-function fits to the edges of a 5~$\mu$m Au dot give an edge sharpness of 275 nm along $x$ and 170~nm along $y$ (FWHM of the fitted Gaussian derivative), which includes both the PEEM imaging and the profile of the emission edge itself. The 150~nm dot is at or below the smallest size this measurement can distinguish. Its $y$ profile has a narrow 150~nm FWHM but long tails, giving an rms width of 100 nm, larger than the 72 nm rms of the fitted edge response. The reported rms sizes are therefore upper bounds, and the
actual emission size may be smaller. The broader Pt profile in Fig.~\ref{Dots_images}(c), recorded under Hg-lamp illumination, is not described by these values (see Supplementary Material).

During the measurements the incident laser intensity on the photocathode surface was maintained within the linear photoemission regime to avoid nonlinear photoemission processes that would otherwise increase the MTE. For emitters with diameters below $1~\mu$m, we observe a pronounced space-charge induced broadening of the emission area, when the photon flux is increased beyond the single-electron-per-pulse regime. This behavior arises from electron-electron repulsion and leads to a significant degradation of the transverse emittance; the details are discussed elsewhere \cite{ullattuparambil:napac2025-tubn03}.

\begin{figure}[htb]
    \centering
    \includegraphics[width=0.99\linewidth]{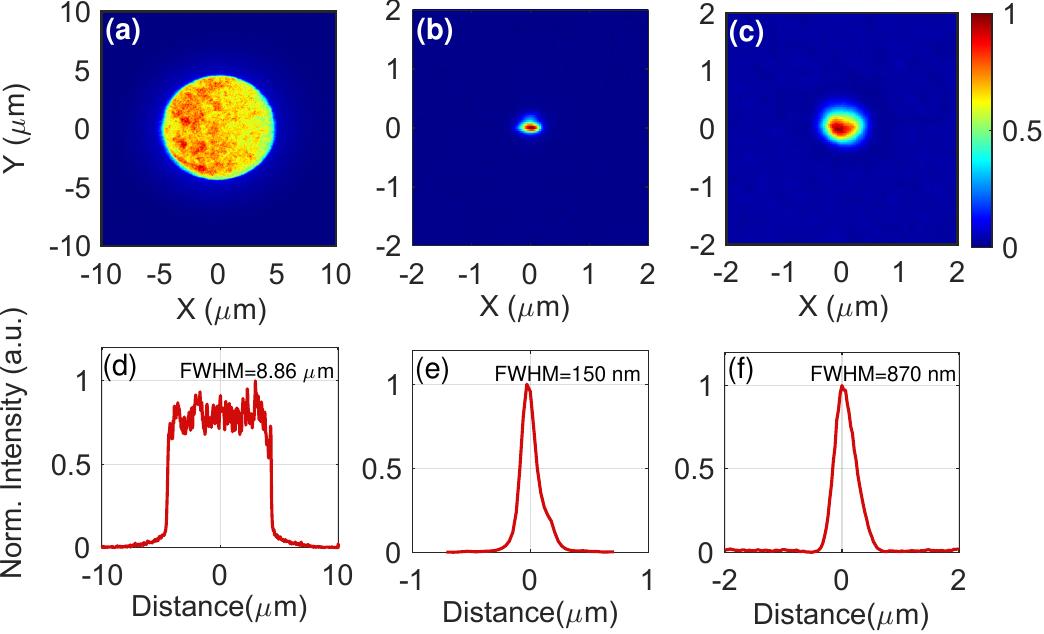}
    
    \caption{Photoemission electron microscopy (PEEM) image of (a) $10~\mu$m diameter gold dot and (b) $150$~nm gold dot on p-type Silicon using a photon energy of 4.28 eV, and (c) Photoemission from a $500$~nm platinum dot on copper via uniform illumination from a continuous wave 5.27 eV Mercury lamp. The color bar shows the photoemission intensity in arbitrary units. Panels (d)--(f) show the corresponding intensity profiles across each dot taken along the vertical (Y) direction. The elongation of (b) along x follows the anisotropy of the measured edge sharpness of larger samples.}
    \label{Dots_images}
\end{figure}

We obtain the extinction ratio from the PEEM images of the Au on p-type and n-type Si system and the Pt on Cu system and plot it as a function of the photon energy in Fig.~\ref{Extinction_ratios}. Our measurements revealed an extinction ratio as low as $2.8\times 10^{-7}$ for gold on p-type silicon, indicating highly suppressed emission from the silicon. Moreover, a distinct difference in ratio trends was observed between gold on n-type and p-type silicon substrates. Interestingly, the QE of n-type silicon did not exhibit the expected suppression below the work function, suggesting additional mechanisms at play beyond the simple work function threshold model. These results highlight the importance of considering not only the work function but also the additional occupied electronic states introduced by doping, when determining photoemission behavior. 

Fig.~\ref{Extinction_ratios} also compares the experimentally obtained extinction ratios to those calculated from equation \ref{eqnQE}. For the silicon samples, the Fermi level position $E_f$ with respect to the valence band maximum was calculated analytically using standard expressions corresponding to a doping concentration of $10^{18} \,\text{cm}^{-3}$. The energy-dependent electronic density of states \(D(E)\) for the constituent materials was obtained from the Materials Project database \cite{horton_accelerated_2025}. The strong agreement between experiment and theory, as evident from Fig.~\ref{Extinction_ratios}, underscores the validity of the model.  In the case of n-type silicon, the partially filled conduction band results in a higher extinction ratio for gold on n-type silicon compared to p-type silicon, even when the photon energy is below the work function of n-type silicon (Fig.~\ref{Extinction_ratios}(a)). This confirms that the distribution of occupied electronic states near the Fermi level plays a decisive role in governing the photoemission yield, particularly in the near-threshold regime. A comparable level of agreement is also observed for the Pt/Cu system as shown in Fig.~\ref{Extinction_ratios}(b). The agreement between the theoretical and experimental values of the extinction ratios is noteworthy, especially given that several of the materials under consideration likely have a layer of native oxide and organic contamination from the nanofabrication process.

\begin{figure}[htb]
    \centering
    \includegraphics[width=1\linewidth]{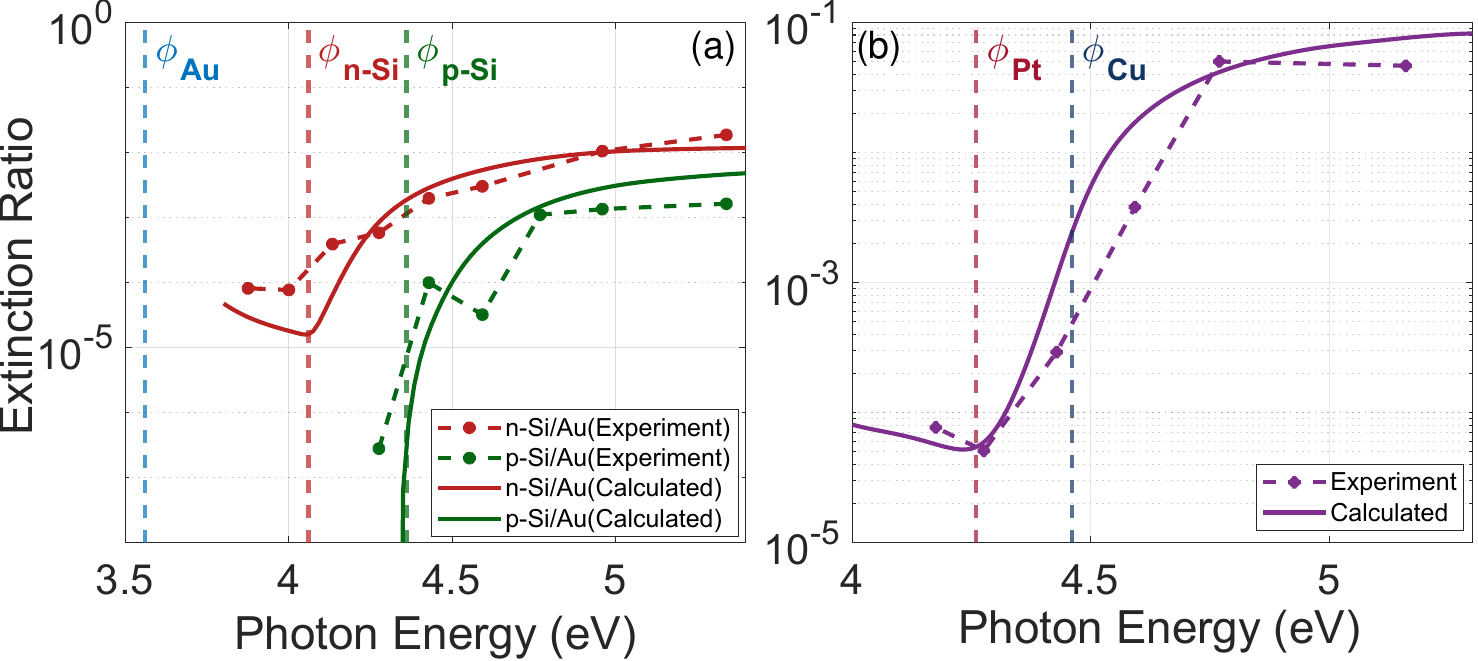}
    
    \caption{Variation of the extinction ratio as a function of photon energy for two photoemission-contrast--engineered photocathodes. (a) Gold on Silicon and (b) Platinum on Copper. The work functions of the constituent materials are indicated by $\phi_{Au}$, $\phi_{n-Si}$,  $\phi_{p-Si}$,  $\phi_{Pt}$ and $\phi_{Cu}$.}
    \label{Extinction_ratios}
\end{figure}

Our results can be readily applied to existing photoemission systems. First, we note that with lithographically defined emitters, the complexity of laser shaping is significantly reduced, particularly for beams with space charge that require hard-edges for emittance compensation \cite{Pierce2020, Hoffmann2025, reisernonlin, blowoutmusumeci}, or for applications that challenge the diffraction limit\cite{Filippetto2022}. 
Second, our technique enables the use of $\sim100$~nm or smaller emission sizes to obtain extremely small emittances. The transverse emittance from the Au dots on the Si substrates was calculated from Eq.~\ref{Emittance_eqn} by using the emission size and the transverse momentum distributions measured using the PEEM. The transverse emittance values are summarized in Table S1 of the Supplementary Information. As expected the transverse emittance decreases with decreasing emission area and the minimum value of 36 pm-rad was obtained in one of the transverse directions from the $150$~nm diameter gold dot on p-type silicon; because the measured size includes the finite edge sharpness, this is an upper bound. Even this upper bound is within a factor of three of 13.25 pm-rad - the smallest value obtained from photo-excited field emission tips in transmission electron microscopes \cite{feist2017ultrafast}. However, unlike sharp tips, these photoemitters on flat substrates might be readily incorporated in high-field photoinjectors with minimal modification. Smaller emittances could be achieved by reducing the emission area further.

 The smallest possible effective emission size is also limited by the extinction ratio. The rms effective emission size $\sigma_{\mathrm{eff}}$ can be given by 
$\sigma_{\mathrm{eff}}
=
\sqrt{
\frac{\sigma_{\mathrm{em}}^4+\beta\sigma_\mathrm{l}^4}
{\sigma_{\mathrm{em}}^2+\beta\sigma_\mathrm{l}^2}
}$, where $\sigma_{\mathrm{em}}$ is the emission size, $\sigma_\mathrm{l}$ is the laser spot size and $\beta$ is the extinction ratio. Assuming an aggressively small laser spot size of 100 nm, an emission size of 2 nm and an extinction ratio of $10^{-7}$ as demonstrated using the Au on p-doped Si system, we can obtain an rms effective emission size of 2.5 nm, which would produce emittances near the uncertainty principle limit. Such small laser spot sizes could be feasible via the use of high numerical aperture immersion lenses embedded in the substrate \cite{Karkare2026Spatiotemporal} or via plasmonic focusing of light \cite{kachwala_harnessing_2024}. Thus our technique can potentially lead to achieving emittances that are only limited by the uncertainty principle.

Our photoemitters are not perfectly flat, and their morphology plays a role in the emission dynamics. These emitters have a thickness of less than 100 nm above or below the non-emitting surface. This 3-D photoemitter geometry as well as the difference in work functions between the photoemitter and the non-emitting surface result in local electrostatic fields. These fields apply transverse forces to the emitted electrons which can change the effective MTE of the emitted beam. The 3-D geometry can be viewed as a kind of physical roughness, and the work function difference as a kind of chemical roughness. The effect on MTE due to physical roughness is proportional to $eE_0 h^2/\lambda$, where $e$ is the electron charge, $E_0$ is the accelerating field, and $h$ and $\lambda$ are the characteristic height and width of the physical roughness variations, which in this case would be the emitter height ($h$) and radius ($R$) \cite{Bradley1977Roughness}. The effect due to chemical roughness is proportional to $(e\Delta V)^2/\lambda E_0$, where $e\Delta V$ is the characteristic amplitude of the work function variations, and in this case is given by the work function difference \cite{Karkare2015-Roughness}. Thus, a reasonable ansatz for the effect on MTE in these emitters is that it is proportional to % \(\frac{(\Delta V-E_0 h)^2}{RE_0}\)
${(\Delta V-E_0 h)^2}/{RE_0}$.

In a forthcoming paper, we demonstrate this expression can be derived formally. One implication is that it is possible to optimize the photoemitter height to minimize the contribution to the MTE. As an order of magnitude estimate, we find that for $e\Delta V$=$1~\mathrm{eV}$, $E_0$= $100~\mathrm{MV/m}$, $R$ = $h$ = $100~\mathrm{nm}$, the contribution to the MTE is on the scale of $10~\mathrm{meV}$. The effect on the MTE is primarily due to fields near the edges of the emitters. For certain geometries, such as when the emitting area is recessed as in the case of the GaAs(Cs/O) emitters, the longitudinal fields at the edges suppress photoemission from this region. Consequently, the effect of the electrostatic fields on the MTE will be reduced. This implies the possibility of fabricating emitters whose effective size is even smaller than their physical size while simultaneously minimizing the effects of the electrostatic fields on the MTE. %Using this in combination with smaller features emission areas as small as 2 nm are conceivable, opening a possible route to the uncertainty limited emittance. 

Beyond the high extinction-ratio but-low-QE Au-Si and Pt-Cu systems we also show that lithography based fabrication procedures followed by Cs deposition or activation can be used to make $\mu$m and/or sub-$\mu$m scale high quantum efficiency emitters based on GaAs(Cs/O), Cs$_3$Sb, and Cs-Au emitters. The cesiated Au emitter (Cs-Au) exhibited a QE of  0.3\% at 532 nm with an extinction ratio of $10^{-3}$. 
The GaAs(Cs/O) emitters demonstrated percent-scale QE at 780~nm, and also demonstrated a spin-polarization of 45\%, as measured via Mott polarimetry. Thus nanolithography processing does not preclude achieving the pristine surface required for spin polarized emission. Details of the fabrication and measurements of all these systems are presented in the supplementary material. 

We have demonstrated a general approach for nanoscale electron-beam patterning based on engineered photoemission contrast. By lithographically defining regions of differing photoemission efficiency through work-function and electronic-structure contrast, we achieve spatially confined emission with feature sizes as small as $150~\mathrm{nm}$ diameter. The technique is compatible with a wide range of material systems, including robust metal photocathodes, semiconductor photocathodes with high quantum efficiency, and spin-polarized emitters. Our measurements and modeling show that the achievable photoemission contrast is governed not only by work-function differences but also by the electronic density of states near the Fermi level. This method enables nanoscale electron-source patterning independent of the optical diffraction limit and may provide a scalable route to structured electron beams with emittances approaching the uncertainty limit for accelerator-based light sources, ultrafast electron diffraction and microscopy, and emerging quantum-electron applications.

Localization is a requirement for ordered beams. Recently, signatures of one dimensional crystallized electron beams have been observed from emission from sharp tips \cite{DiGiulio2026}. In general for ordered beams it is also critical to control both the location and the temperature of the emitted beam. The linear photoemission employed here, as compared, e.g., to multiphoton photoemission in plasmonic structures \cite{kachwala_harnessing_2024}, has the benefit of directly enabling small emission temperatures, which may open new avenues for beam-ordering experiments in multiple dimensions.

\emph{Acknowledgments:} A.U., M.K. and M.M.R. are equally contributing first authors. S.K. and J.M. are equally contributing senior authors. This work is supported by the NSF
Center for Bright Beams under Grant No. PHY-1549132
and Department of Energy Office of Science under Grants
No. DE-SC0021092, No. DE-SC0021213, No. DE-SC0026107, No. DE-SC0020144, and No. DE-SC0024845. This work was performed in part at the Cornell NanoScale Facility, an NNCI member supported by NSF Grant NNCI-2025233. J.M. is a co-founder of Cayuga Beam Systems.
\bibliography{references}% Produces the bibliography via BibTeX.

\clearpage
\onecolumngrid

% Supplementary citations and bibliography are isolated from the main paper.
\begin{bibunit}[apsrev4-2]
\clearpage

\begin{center}
    \textbf{\Large Supplementary Information}
\end{center}

%\vspace{1em}

\maketitle

\beginsupplement

\section{Fabrication Methods}

\subsection{Gold Nanodots on Silicon (p-type and n-type)}
The fabrication of nanodots on silicon began with spin-coating a bilayer resist stack consisting of 200 nm PMMA 950 K, diluted 1:1 with anisole, on top of 185 nm PMMA 495 K. The diluted PMMA 950 produced a thinner, uniform top layer, enhancing resolution and ensuring a reliable undercut profile when combined with the 495 K bottom layer. This bilayer system is widely used to facilitate clean lift-off. Patterning was performed using electron-beam lithography (EBL) with a 100 keV Elionix system. Following exposure, the resist was developed in a 1:3 MIBK:IPA solution, selectively removing the irradiated regions and opening features down to the silicon substrate.

\begin{figure}[h!]
    \centering
    \includegraphics[width=0.8\linewidth]{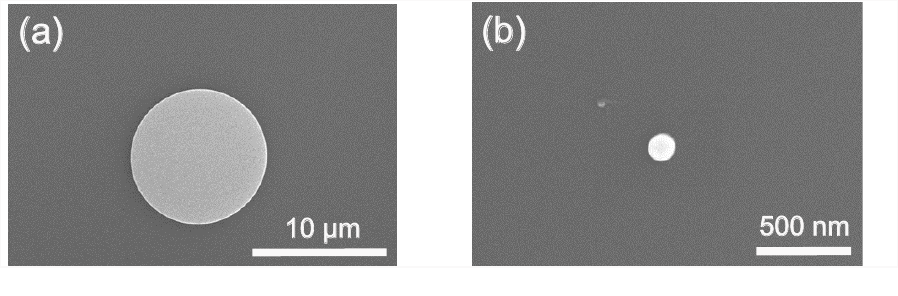}
    \caption{Scanning electron microscope
(SEM) image of gold dots on the p-type Si substrate with diameters (a) $10~\mu m$ and (b) $150$~nm.}
    \label{fig: Au dot_SEM}
\end{figure}

\begin{figure}[h!]
  \centering
  \includegraphics[width=0.70\linewidth]{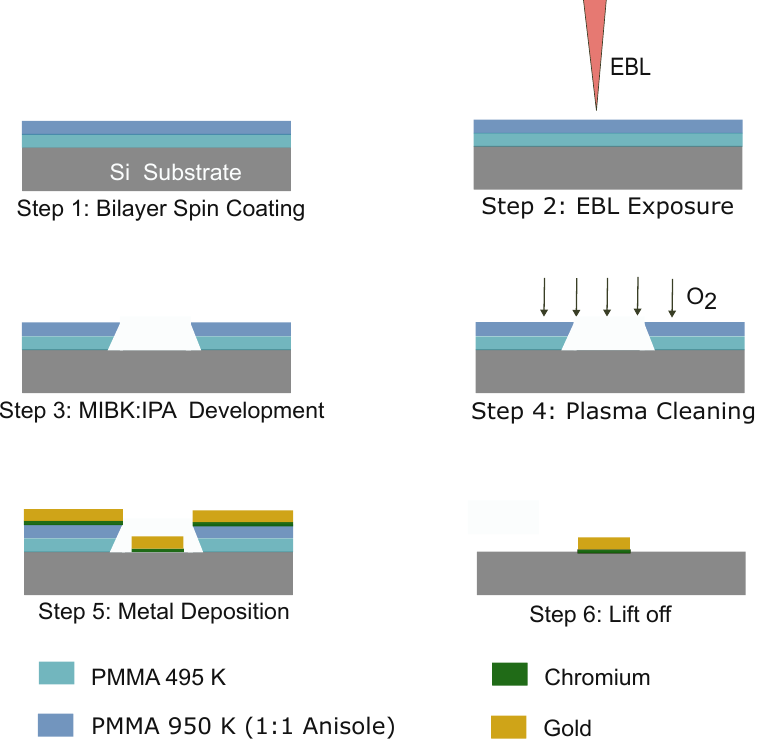}
  \caption{
  Schematic illustration of the fabrication process for Au nanodots on Si. 
  The procedure includes bilayer spin coating of PMMA 950K (1:1 anisole) and PMMA 495K, 
  electron-beam lithography (EBL) exposure at 100\,keV using an Elionix system, 
  development in MIBK:IPA (1:3), O$_2$ plasma cleaning, 
  Cr (5\,nm) / Au (85\,nm) deposition by e-beam evaporation, 
  and lift-off in Remover PG at 70\,$^\circ$C. 
  The resulting arrays consist of uniform, well-defined gold nanodots on the silicon substrate.
  }
  \label{fig:AuSi_fab_schematic}
\end{figure}

After development, the patterned substrates were treated with an O$_2$ plasma to remove residual resist and enhance surface adhesion. A 5~nm chromium adhesion layer was then deposited, followed by an 85~nm gold layer using electron-beam evaporation. Lift-off was carried out by immersing the samples in Remover~PG at 70$^\circ$C, which dissolved the PMMA bilayer and left only the metal nanodots on the silicon substrate. The samples were subsequently rinsed with isopropanol (IPA) to remove any remaining resist and solvent residues. This process yielded uniform, well-defined gold nanodot arrays (SEM images shown in Fig.\,\ref{fig: Au dot_SEM}) suitable for subsequent optical and electron emission studies. The schematic of the fabrication process is shown in Fig.\,\ref{fig:AuSi_fab_schematic}.

\subsection{Platinum Dots on Copper}
The platinum dots on copper background were also fabricated using a lift-off procedure. This was done at the Cornell NanoScale Facility. A $10~\mathrm{nm}$ layer of tungsten followed by a $100~\mathrm{nm}$ layer of copper was deposited via sputter deposition. The substrate was then coated with lift-off resist followed by a layer of deep UV resist. The substrate was illuminated using $248~\mathrm{nm}$ light in an ASML PAS 5500/300C stepper. The pattern was developed by submerging the substrate in Microposit MF321. Then an approximately $150~\mathrm{nm}$ layer of platinum was evaporated using electron beam evaporation, after which the remaining resist was removed using AZ 300T resist remover. In the process, the platinum on the photoresist is also removed, leaving behind only the platinum dots desired.
\newpage
\subsection{Yttrium Oxide Patterns on Silicon}

Yttrium (Y) thin films were deposited onto bare silicon (Si) dies and polished copper (Cu) discs via RF magnetron sputtering. To achieve localized deposition, a pinhole shadow mask was utilized during the sputtering process. The final film thickness was characterized at approximately 200 nm using laser confocal microscopy. Energy-dispersive X-ray spectroscopy (EDX) of the deposited films revealed the presence of oxygen (O) and fluorine (F) at low weight percentages. Subsequent analysis of the sputtering target confirmed similar contamination levels, despite a labeled purity of 99.9\%. Given that calibration runs were performed to remove surface oxides, the persistent O and F levels suggest bulk contamination within the source material, potentially due to oxidation during storage.

\begin{figure}[h!]
    \centering
    \includegraphics[width=0.4\linewidth]{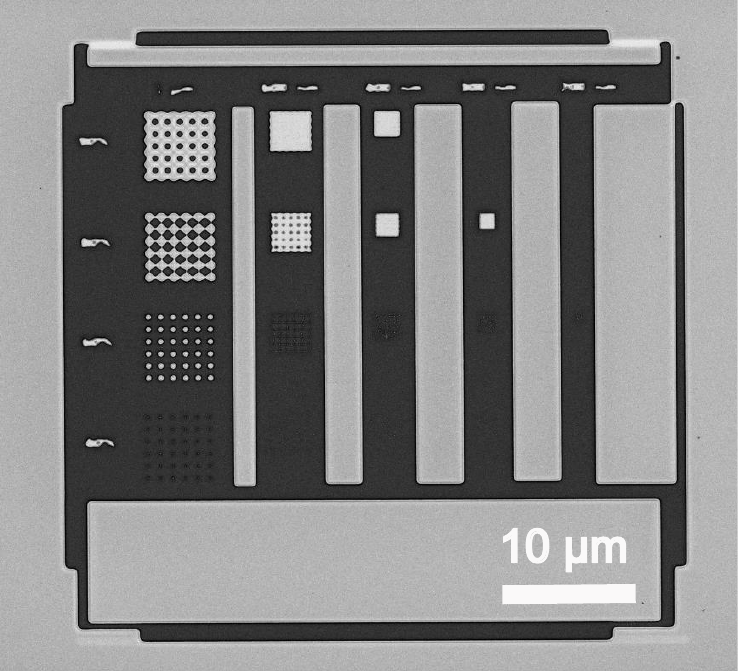}
    \caption{SEM image showing nanoscale arrays and grid patterns of Y-O on a silicon substrate.}
    \label{fig:Y-O SEM}
\end{figure}

The fabrication of the photocathode nano-emitter regions was performed using a Xe-Plasma Focused Ion Beam (PFIB, Thermo Fisher Helios) to selectively mill the Yttrium (Y) film. To optimize the patterning, beam diameters were varied between a minimum of 140 nm (at 100 pA) and a maximum of approximately 500 nm (at 4 nA). Milling strategies employed both multi-pass techniques with a 1 $\mu$s dwell time and single-pass milling with a 60 $\mu$s dwell time. A target milling depth of 300–400 nm was set—utilizing the default Silicon (Si) milling recipe—to ensure complete removal of the Y layer and substrate over-etching for distinct isolation. This PFIB-based approach enabled the fabrication of arbitrary geometries, ranging from complex image patterns to circular discs with diameters from 5 $\mu$m down to a minimum feature size of approximately 185 nm. Fig.\,\ref{fig:Y-O SEM} shows an SEM image of the resulting nanoscale Y-O patterns on the silicon substrate, including arrays and grid structures with submicron feature sizes.

\newpage
\subsection{Gallium Arsenide (GaAs) Dots }

\begin{figure}[h!]
    \begin{center}
    \subfloat[SEM image of the tiled GaAs nano-emitters]{
        \includegraphics[width=0.95\textwidth]{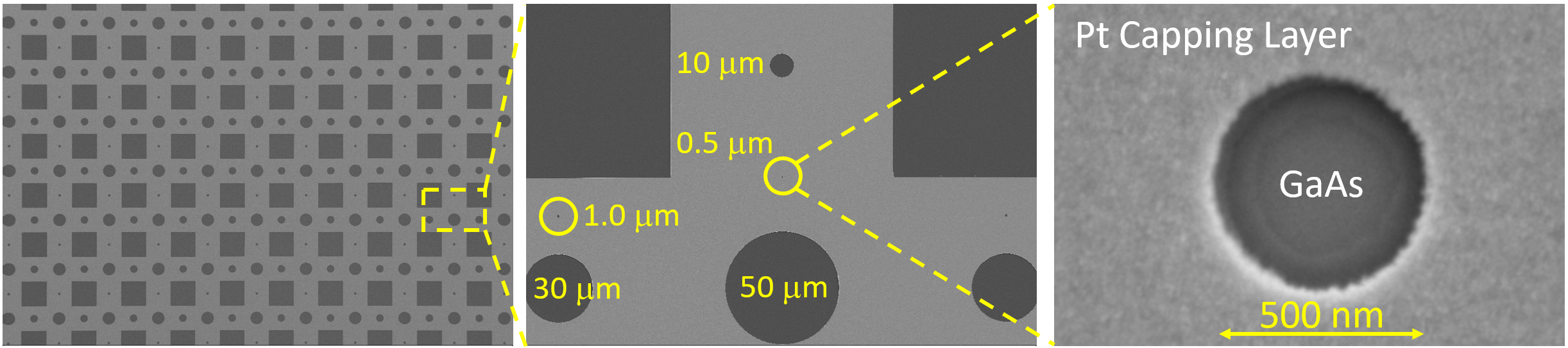}
        \label{subfig:GaAs_SEM}
    }
    \\
    \subfloat[Measured QE map]{
        \includegraphics[width=0.28\textwidth]{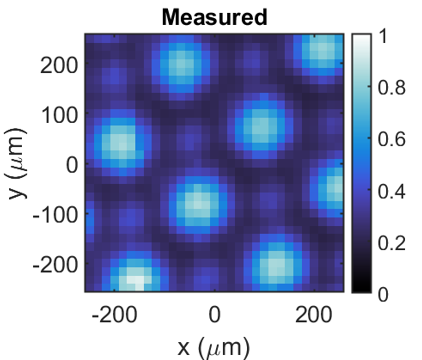}  % Adjust width to fit
        \label{subfig:gaas_qescan}
    }
    \subfloat[QE vs. time during  activation]{
        \includegraphics[width=0.31\textwidth]{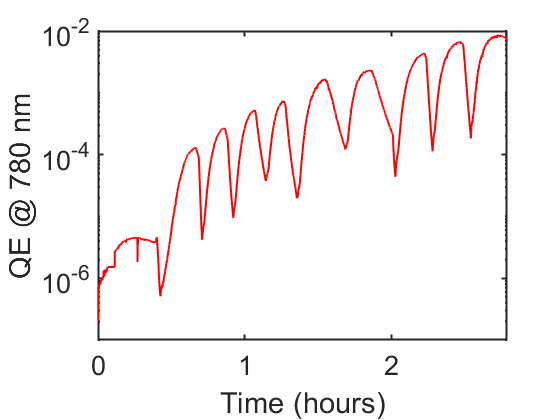}  % Adjust width to fit
        \label{subfig:gaas_qe}
    }
    \subfloat[ Spin polarization vs. wavelength   ]{
        \includegraphics[width=0.31\textwidth]{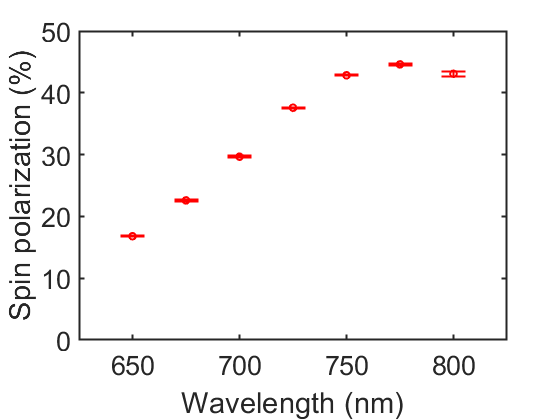}  % Adjust width to fit
        \label{subfig:gaas_spin}
    }
    \caption{(a) SEM image of the tiled GaAs nano-emitters, a zoom-in showing features with diameters of 0.5, 1, 10, 30, and 50~$\mu$m, and an image of the smallest feature with a diameter of 0.5~$\mu$m (b) Measured QE map via laser raster of the cathode array ($\lambda=532$~nm); (c)  QE vs. time during Cs/O activation showing typical ``yo-yo" activation procedure ($\lambda=780$~nm); (d) Spin polarization vs. wavelength measured with Mott polarimetry. }
\end{center}
\end{figure}

We prepared the GaAs nano-emitters at the Cornell NanoScale Facility (CNF) by image-reversal photolithography and metal lift-off. A p-doped GaAs wafer was coated with a 1~$\mu$m layer of OiR 620-7i positive i-line resist and patterned at 365~nm with a GCA AutoStep 200 DSW wafer stepper, providing feature sizes down to approximately 400-600 nm. Hot ammonia gas treatment then reversed the exposed resist image, and a subsequent flood exposure and development in Microposit MF-321 left an undercut profile suitable for lift-off. The sample was then cleaned with an O$_2$ plasma. A CVC SC4500 e-beam evaporation system was used to deposit 20 nm of Cr followed by 50 nm of Pt. Finally, the resist was dissolved in AZ 300T at room temperature, leaving the patterned Pt regions on GaAs shown in Fig.\,\ref{subfig:GaAs_SEM}. 

Before being placed in vacuum, the patterned wafer is soaked in 1\% HF for 60 seconds and then rinsed and bagged in nitrogen for transport to the vacuum system. In vacuum, it is annealed at 600$^\circ$C for at least 24 hours before a typical ``yo-yo'' style activation with Cs/O. The QE during this activation at 780 nm is shown in Fig.\,\ref{subfig:gaas_qe}. A map of the QE was taken with a 532 nm laser in a separate setup, as shown in Fig.\,\ref{subfig:gaas_qescan}, showing the correct patterned features, though blurred by the 25 micron width of the excitation laser. From this scan, we can tell that the contrast in QE between GaAs and Pt at 532 nm is at least a factor of 40, possibly much higher, with our knowledge limited by the blurring from the laser. Finally, the spin polarization of the patterned surface was measured as a function of the excitation wavelength using a Mott polarimeter, as shown in Fig.\,\ref{subfig:gaas_spin}, peaking with 45\% spin polarization at 780 nm, typical for GaAs.

\newpage
\subsection{Cesiated Gold Dot}

A single gold dot with a diameter of 1 µm was fabricated on a p-type silicon substrate using the same fabrication process described previously. Following fabrication, the sample was cesiated in an ultra-high vacuum (UHV) chamber for 30 minutes and then immediately transferred to the PEEM for imaging.

\begin{figure}[h!]
    \centering
    \includegraphics[width=0.62\linewidth]{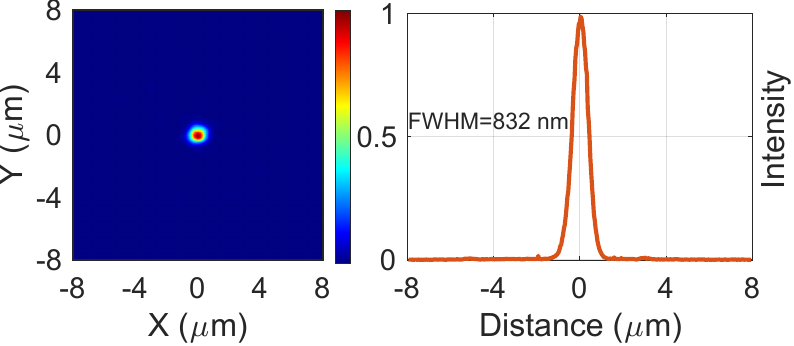}
    \caption{Photoemission electron microscopy (PEEM) image of a 1 $\mu m$ cesiated gold dot on cesiated Silicon (p-type), acquired at a photon energy of 1.85 eV, and the corresponding intensity profiles across the dot. The color bar indicates the photoemission intensity in arbitrary units as measured by the PEEM. }
    \label{fig:Au_Cs_dot}
\end{figure}

PEEM images of the gold dot were acquired using illumination at a wavelength of 670 nm, for which the extinction ratio was better than $10^{-7}$. The resulting image is shown in Fig.\,\ref{fig:Au_Cs_dot}. The quantum efficiency of the sample measured at 532 nm was approximately 0.3\%, while the extinction ratio at this wavelength was $10^{-3}$.

\subsection{Patterned Alkali Antimonide Photocathodes}

One means to spatially engineer the quantum efficiency of thin-film alkali antimonide photocathodes is to pattern the composition of the substrate upon which they are grown. This was explored in some of our previous work \cite{Zhang2026PRAB}.  Here, a thin, patterned copper layer was chosen as it is known to form an alloy with Sb \cite{Smedley2011}, which then affects alkali antimonide QE. Though the QE of the resulting patterned cathode was high, 3\% at 500 nm and 9\% at 400 nm, the QE contrast between regions grown on and off the copper was only around a factor of 2. The distance scale of the transition in QE between regions was unresolvable, limited by our 20~$\mu$m laser spot size. While providing only mild contrast, this technique might be useful in more sharply defining QE edges for large bunch charge operation, and could be optimized further. We now turn to alternative methods to create high contrast, nanoscale alkali antimonide emitters. 

\begin{figure}[h!]
    \centering
    \includegraphics[width=0.6\linewidth]{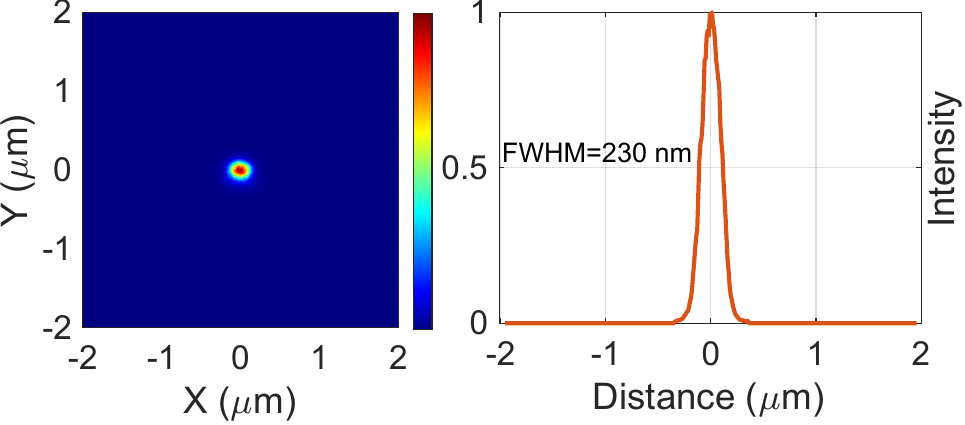}
    \caption{Photoemission electron microscopy (PEEM) image of a 200 nm cesium antimonide dot on cesiated Silicon, acquired at a photon energy of 2.33 eV, and the corresponding intensity profiles across the dot. The color bar indicates the photoemission intensity in arbitrary units as measured by the PEEM. }
    \label{fig:Cs3Sb dot}
\end{figure}

\begin{figure}[h!]
    \centering
    \includegraphics[width=0.65\linewidth]{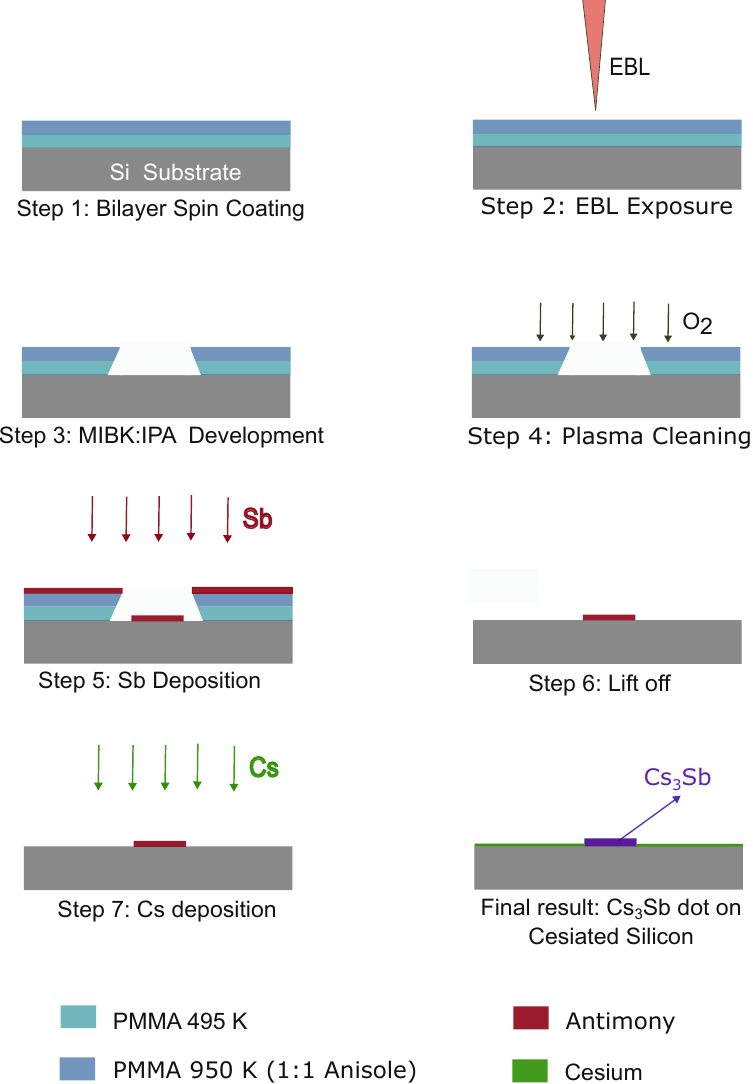}
    \caption{Schematic illustration of the fabrication process for cesium antimonide on cesiated silicon.}
    \label{fig:Cs3Sb fabrication}
\end{figure}

Using the same work function contrast approach as the metallic islands above, cesium antimonide dots with diameters of 200 and 500 nm were fabricated and studied. The fabrication procedure was similar to that used for gold dots. After electron beam lithography and plasma cleaning, approximately 80~nm of antimony was uniformly deposited on the substrates inside a UHV alkali antimonide growth chamber maintained at a pressure of $10^{-10}$~Torr. The antimony-coated substrate was then removed from the UHV environment for the lift-off process, resulting in antimony dots on silicon. Subsequently, the sample was reintroduced into the UHV chamber, where cesium deposition was carried out. The schematic of the fabrication process is given in Fig.\,\ref{fig:Cs3Sb fabrication}. Finally, the photocathode consisting of cesium antimonide dots on cesiated silicon was transferred to the PEEM system at a pressure of $10^{-10}$~Torr for photoemission measurements. The PEEM image is shown in Fig.\,\ref{fig:Cs3Sb dot}.

\clearpage

\newpage
\section{PEEM Measurements}

\subsection{Edge Sharpness}

\begin{figure}[h!]
    \centering
    \includegraphics[width=0.8\linewidth]{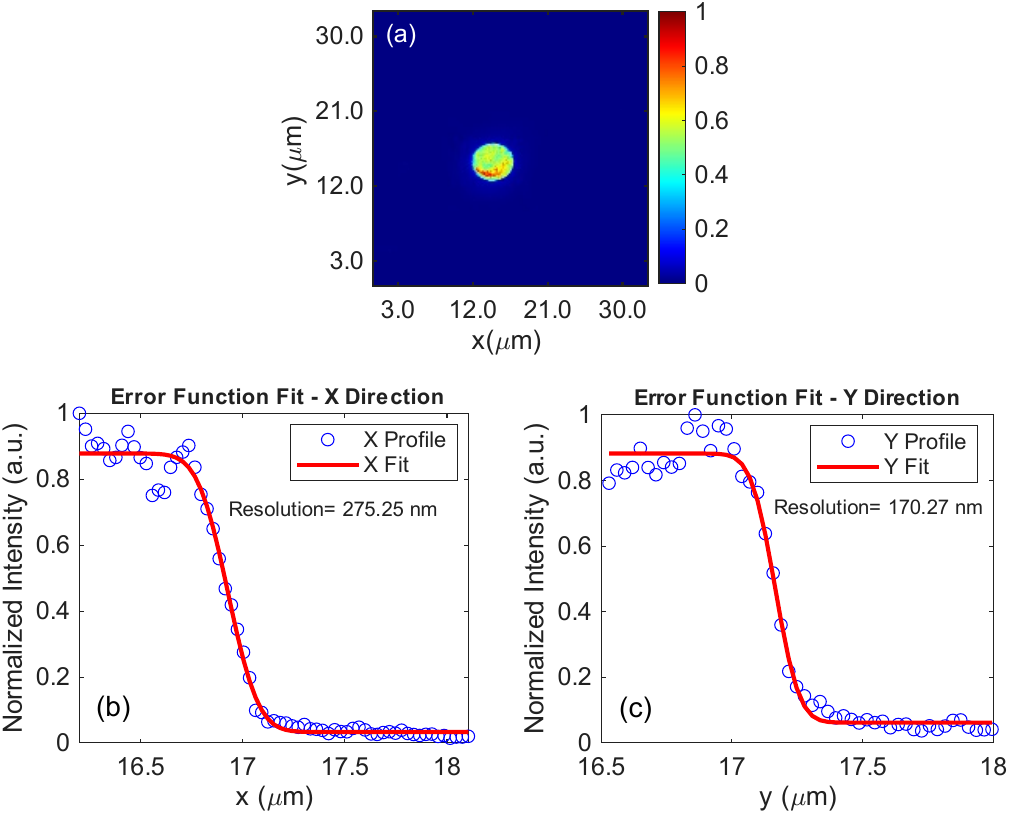}
    \caption{(a) PEEM image of a 5 µm dot acquired at a photon energy of 4.28 eV. (b) Intensity profile across the transition edge along the $x$ and (c) $y$ directions. The edge transitions are fitted with an error function.}
    \label{PEEM resolution}
\end{figure}

An image of a 5~$\mu$m diameter gold dot on a p-type silicon substrate acquired at a photon energy of 4.28~eV was used to measure the edge sharpness of the PEEM images. Intensity profiles across the transition edges of the dot were fitted with error functions, and the FWHM of the derivative of each fit was taken as the edge sharpness. The value varies depending on which edge is selected; for the representative rightmost and top edges shown in Fig.~\ref{PEEM resolution}, it is 275~nm along $x$ and 170~nm along $y$.

The PEEM image and the corresponding intensity profiles across the transition edge are shown in Fig.\,\ref{PEEM resolution}.

\begin{figure}
    \centering
    \includegraphics[width=1\linewidth]{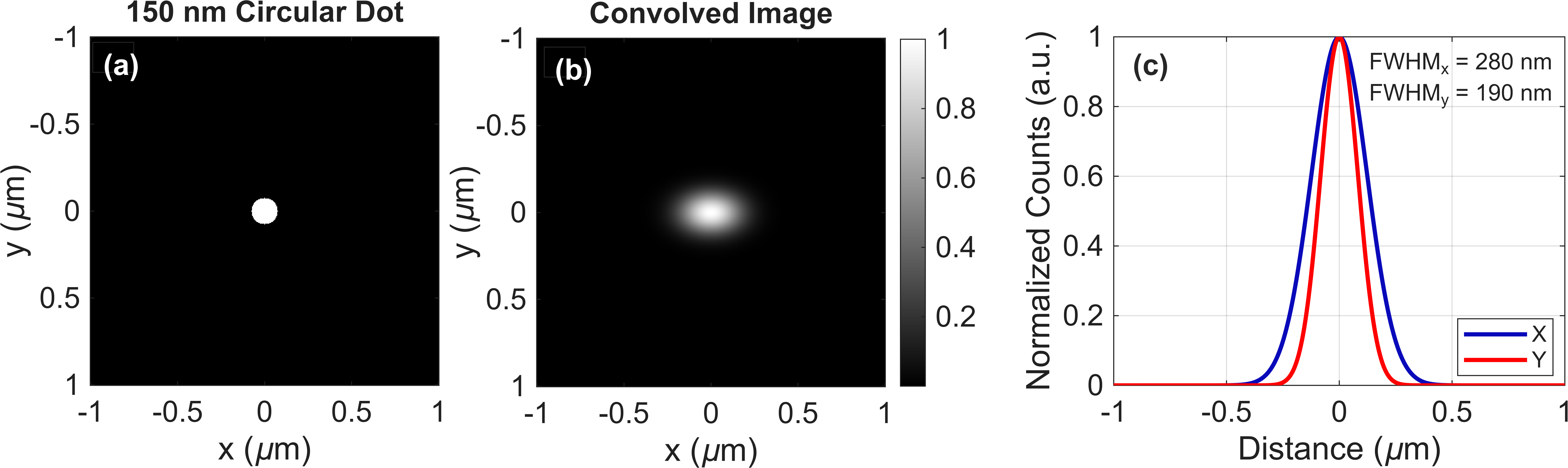}
    \caption{(a) Schematic of a 150 nm diameter circular dot. (b) Image obtained by convolving the dot in (a) with a Gaussian point spread function (PSF) having full width at half maximum (FWHM) values of 275.25 nm in the x-direction and 170.27 nm in the y-direction. (c) Normalized intensity line profiles of the convolved image along the x- and y-directions, yielding FWHM values of 280 nm and 190 nm, respectively. }
    \label{fig:convolved fwhm}
\end{figure}

The derivative of the fitted error function, treated as an effective Gaussian point-spread function (PSF) of the PEEM measurement, was convolved with a schematic image of a 150 nm diameter dot. The resulting convolution is shown in Fig.~\ref{fig:convolved fwhm}. The convolved image reproduces the $x$ width but overestimates the
$y$ FWHM (190 vs. 150~nm); the $y$ profile is non-Gaussian, so a single Gaussian does not fully describe the edge response.  The edge sharpness may therefore reflect the PEEM imaging resolution, the physical profile of the dot edge, or transverse surface potentials at the boundary; we cannot separate these contributions.

\newpage
\subsection{Energy Distribution Measurements}
\begin{figure}[h!]
    \centering
    \includegraphics[width=0.7\linewidth]{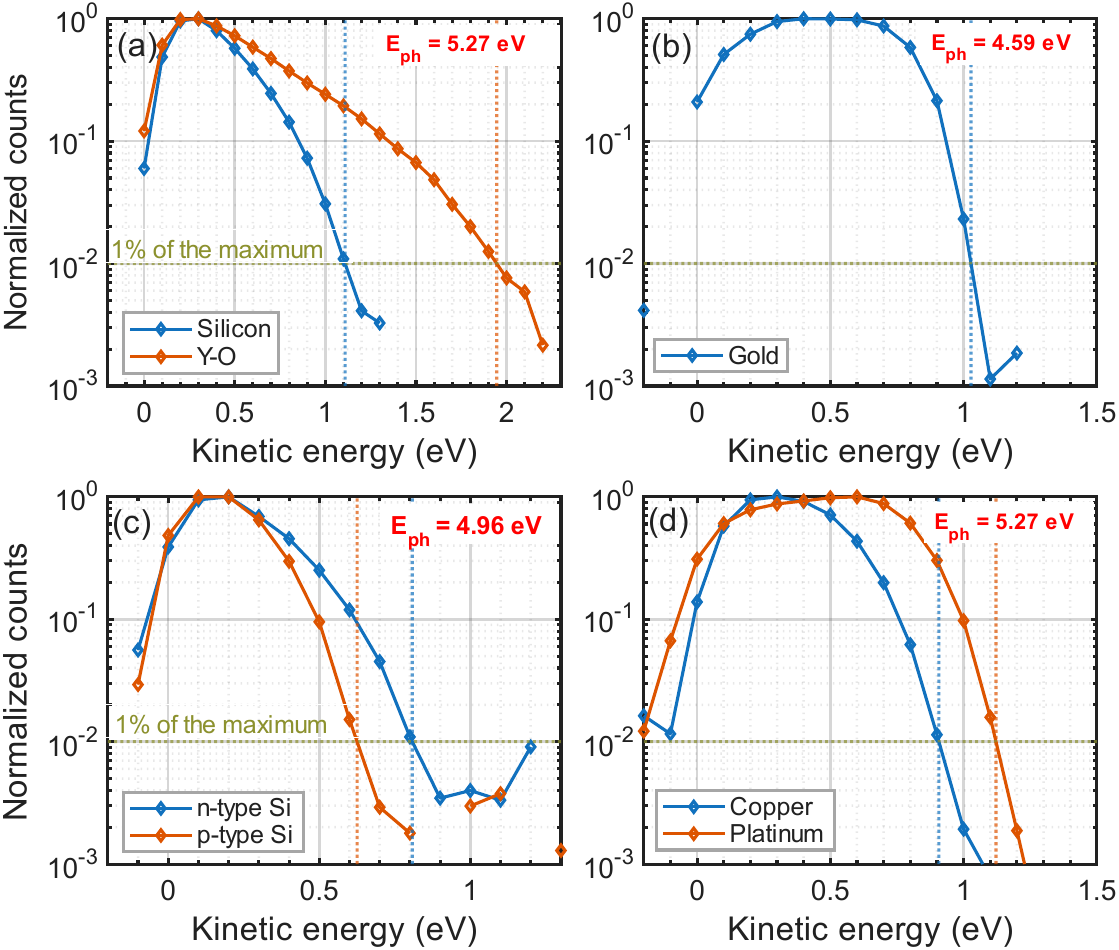}
    \caption{Photoemission electron energy spectra (PEES) of emitted electrons from (a) silicon and Y-O, (b) gold, (c) n-type and p-type silicon, and (d) copper and platinum, used to determine the maximum kinetic energy. The 1\% of maximum intensity level and the maximum kinetic energy are indicated by dotted lines. The corresponding photon energies at which the energy distribution measurements were performed are also indicated in the respective figures.}
    \label{fig:Energy_distributions}
\end{figure}

The measurements were performed using a femtosecond pulsed laser operating at a repetition rate of 500 kHz with a pulse duration of 150 fs. The laser output was generated by an Optical Parametric Amplifier (Light Conversion Orpheus) pumped by a Light Conversion Pharos system. The beam was incident on the sample at an angle of 65$^\circ$ relative to the surface normal and was focused to a spot size of approximately 100 ${\mu}$m (FWHM) using a lens. The real-space field of view in the photoemission electron microscope (PEEM)\cite{noauthor_peem_nodate} was selected such that the size of the dot was significantly smaller than the field of view. 
The position- and energy-resolved measurement capabilities of the PEEM were utilized to record the photoemission electron energy spectra (PEES)\cite{kachwala2023demonstration} of the emitted electrons. During the PEES and MTE measurements, the detection region was spatially restricted so that only electrons originating from the selected area (either the nanodot or the surrounding background) were collected. The work function $\phi$ was calculated as
\[
\phi = \hbar\omega- E_k^{\mathrm{max}},
\]
where $\hbar\omega$ is the photon energy and $E_k^{\mathrm{max}}$ represents the maximum kinetic energy of the emitted electrons, defined as the energy at which the photoemission intensity decreases to 1\% of the peak value of the energy distribution curve. The 1\% criterion was chosen as it corresponds to the lowest signal level reliably distinguishable above the noise floor of the PEES measurement. Fig.\,\ref{fig:Energy_distributions} shows the experimentally obtained photoemission electron energy spectra (PEES) for different constituent materials studied. The corresponding work functions of Y-O, gold, $n$-type silicon, $p$-type silicon, copper, and platinum were determined to be 3.2, 3.59, 4.16, 4.36, 4.37 and 4.17~eV, respectively, with an estimated uncertainty of $\pm$0.1~eV.

\begin{figure}
    \centering
    \includegraphics[width=0.8\linewidth]{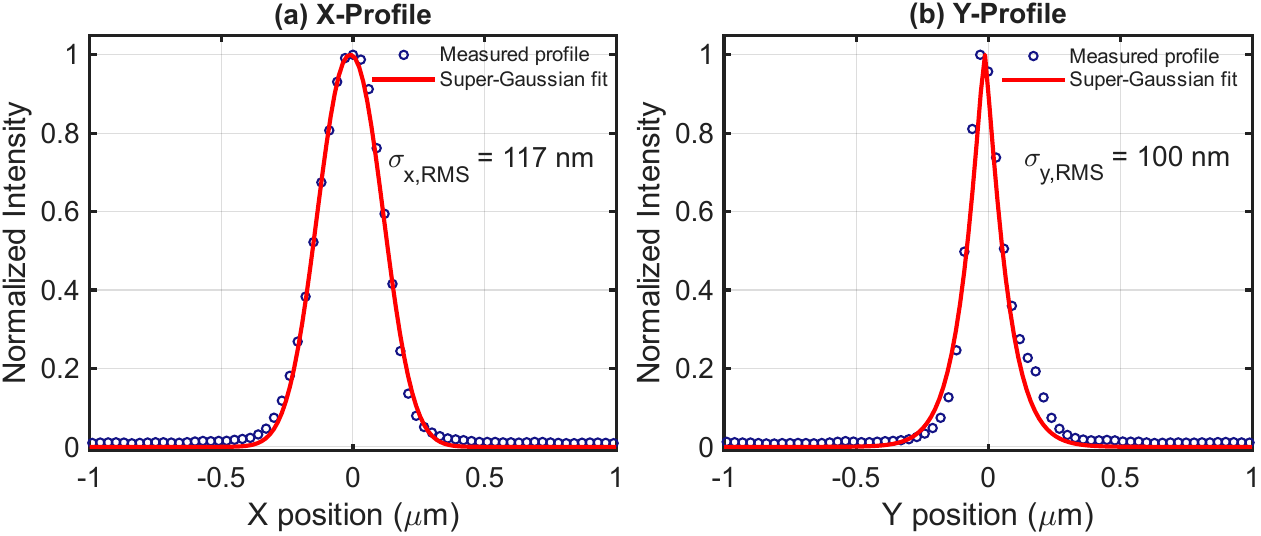}
    \caption{Normalized emission profiles of a 150 nm diameter dot along the (a) $x$ and (b) $y$ directions. 
The measured profiles are fitted with super-Gaussian distributions with orders 1 and 0.6, respectively. The RMS sizes obtained from the fitted distributions are 
$\sigma_{x,\mathrm{RMS}} = 117~\mathrm{nm}$ and 
$\sigma_{y,\mathrm{RMS}} = 100~\mathrm{nm}$.}
    \label{150nm_X_Y}
\end{figure}

\subsection{MTE and Emittance}

MTE measurements were performed by operating PEEM in k-space mode with a sub-$8~mÅ^{-1}$ k-space resolution. During the MTE measurements also, the detection region was spatially restricted so that only electrons originating from the selected area were collected. The measurement procedure has been described in detail elsewhere\cite{kachwala2022quantum}. The normalized transverse emittance of the electron bunch in the transverse directions $x$ and $y$ was calculated using Equation 1 for a photon energy of 4.27 eV. The MTE, root-mean-square (RMS) emission spot
size, and the corresponding normalized transverse
emittance values for gold dots on p-type silicon are summarized in Table\,\ref{emittance table}. For spot sizes greater than 0.2 micron diameter, the \(\sigma_x\) and \(\sigma_y\) were computed directly from the measured spatial distributions of the emitted electrons and are roughly one fourth of the spot diameter, as expected for a flat-top distribution. For the 0.2~$\mu$m and 0.15~$\mu$m spots, the measured spatial distributions deviate from a flat-top profile and are comparable to the spatial resolution of the images (limited by the PEEM resolution or the resolution of the hard edges). For these cases, the measured emission profiles along the $x$ and $y$ directions were fitted with super-Gaussian distributions, and the corresponding RMS sizes, $\sigma_x$ and $\sigma_y$, were obtained from the fitted distributions. Because these sizes include the finite edge sharpness, they and the corresponding emittances are upper bounds. The measured profiles and the corresponding super-Gaussian fits are shown in Fig.\ref{150nm_X_Y}.

\begin{table}[h!]
\centering
\begin{tabular}{ccccccc}
\hline
\textbf{Dot Diameter ($\mu$m)} & \textbf{$\sigma_x$ (nm)} & \textbf{$\sigma_y$ (nm)} & \textbf{MTE (meV)} & \textbf{$\varepsilon_{n,x}$ (pm$\cdot$rad)} & \textbf{$\varepsilon_{n,y}$(pm$\cdot$rad)} \\
\hline
10.0   & 2490 & 2250 & 144.54 & 1324.29 & 1196.65 \\
5.0  & 1290 & 1130 & 159.80 & 721.39  & 631.91  \\
2.0  & 550 & 460 & 99.45  & 242.64  & 202.93  \\
1.0  & 290 & 240 & 174.12 & 169.28  & 140.10  \\
0.5  & 190 & 160 & 149.39 & 102.73  & 86.51   \\
0.2  & 179 & 95 & 95.12  & 77.23   & 40.99   \\
{0.15} & {117} & {100} & {65.95} & 42.03 &  35.93\\

\hline
\end{tabular}
\caption{RMS emission spot size, MTE and normalized transverse emittance along 2 transverse directions for gold nanodot emitters of different diameters on p-type silicon at 4.27 eV photon energy.}
\label{emittance table}
\end{table}

\newpage

\putbib[references]
\end{bibunit}

\end{document}